\documentclass[aps,prl,reprint,groupedaddress,nofootinbib,floatfix]{revtex4-2}
\makeatletter
\AtBeginDocument{\long\def\@makecaption#1#2{\par\vskip\abovecaptionskip
  {\small\rmfamily\leftskip\z@skip\rightskip\z@skip\parfillskip\@flushglue\parindent\z@\@make@capt@title{#1}{#2}\par}\vskip\belowcaptionskip}}
\newcommand{\figcaption}{\def\@captype{figure}\caption}
\newcommand{\tabcaption}{\def\@captype{table}\caption}
\makeatother
\usepackage{graphicx,amsmath,amssymb,bm}
\usepackage[hidelinks]{hyperref}
\newcommand{\vm}{v_{\mathrm m}}
\newcommand{\cb}{\bar c}
\newcommand{\panel}[3]{\begin{minipage}[b]{#1}\centering\includegraphics[width=\linewidth]{#2}\\[1pt](#3)\end{minipage}}
\begin{document}
\title{Black-Hole and Expanding-Universe Regimes of Light\\ in a Space-Time-Periodic Medium}
\author{Sajjad Taravati}
\email{s.taravati@soton.ac.uk}
\affiliation{Faculty of Engineering and Physical Sciences, University of Southampton, Southampton SO17 1BJ, United Kingdom}
\begin{abstract}
Analogue black holes and expanding universes are usually studied in separate systems. We show that one space-time-periodic medium, with modulated permittivity or permeability, hosts both regimes. Plane waves in it obey exactly the equation of a massless field in a spacetime whose scale factor is set by the refractive index. The modulation velocity selects the regime: periodic horizons or a homogeneous oscillating universe. Photon pairs leave mainly forward in the first and symmetrically in the second. Maxwell simulations confirm the classical signature, which is testable at room temperature.
\end{abstract}
\maketitle

\begin{figure*}
\centering
\panel{0.355\textwidth}{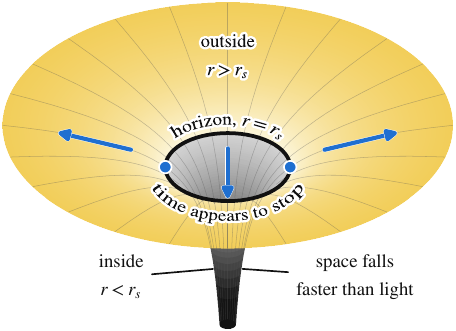}{a}\hspace{0.05\textwidth}\panel{0.455\textwidth}{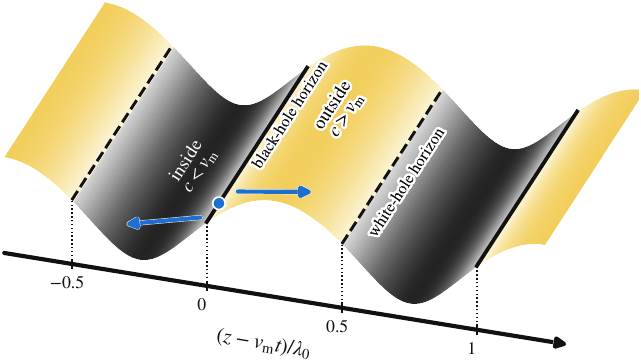}{b}\\[4pt]
\panel{0.2350\textwidth}{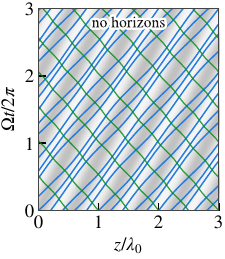}{c}\hfill\panel{0.2350\textwidth}{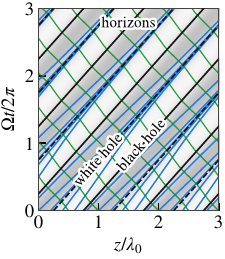}{d}\hfill\panel{0.2350\textwidth}{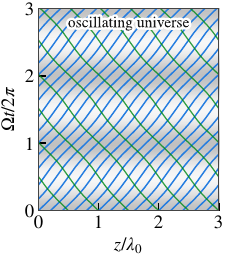}{e}\hfill\panel{0.2801\textwidth}{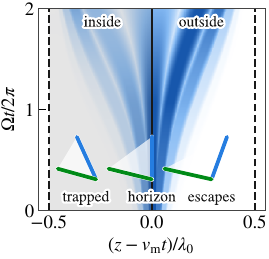}{f}
\caption{Analogy between a black hole and a space-time-modulated medium. (a) Black hole. Space falls inward at $c_0\sqrt{r_s/r}$ in the picture of freely falling observers, shown in two dimensions. To a distant observer, clocks at the horizon appear to stop. (b) Medium in the frame of the modulation, $\cb/\vm=1$ and $m=0.7$. The modulation velocity $\vm$ plays the role of the falling space. In (a) and (b) the height is the net speed of forward (outgoing) light, $c-\vm$ in (b). At the horizon it is zero and this light (blue in all panels) stands still (dots). Outside (yellow), light escapes. Inside (gray), it cannot keep up with the flow, and space and time exchange roles: no light can stay in place. In (b) the pattern repeats, so each black-hole horizon (solid) is followed by a white-hole horizon (dashed), where light collects. (c)--(e) The modulation velocity selects the regime, $m=0.4$: (c) no horizons, $\cb/\vm=1.8$; (d) horizons, $\cb/\vm=1$, lines as in (b); (e) homogeneous modulation, $\cb/\vm=0$, an oscillating universe. Lines: forward (blue) and backward (green) rays. Gray shading: $c^2(z,t)$, darker for faster propagation. (f) Light pulse launched across the black-hole horizon in (b): same horizontal axis, regions, and horizon lines, $m=0.4$. The part outside escapes; the part inside (gray) falls back. Blue: normalized Maxwell field envelope. Wedges: light cones.}
\label{fig:regimes}
\end{figure*}

\textit{Introduction.}---Waves in a moving or time-varying medium can behave as fields in a curved spacetime \cite{Unruh1981,Barcelo2011}. This correspondence has made two effects of quantum field theory accessible in the laboratory: emission from horizons \cite{Hawking1975} and particle creation by an expanding universe \cite{Parker1969}. The two are usually pursued in different systems. Horizons need a flow or a profile that moves at the wave speed, as in optical fibers \cite{Philbin2008}, superconducting lines \cite{Nation2009}, and gratings modulated in space and time \cite{Horsley2023}. Cosmological analogues need a medium that changes everywhere at once \cite{Westerberg2014,Tian2017,Leonhardt2021}.

Space-time-modulated media \cite{Cassedy1963,Sounas2017,Taravati2018,TaravatiKishk2020,Galiffi2022,Engheta2023,TaravatiBragg} contain both limits. A modulation $\cos(\kappa z-\Omega t)$ has a velocity $\vm=\Omega/\kappa$ that is set by the relative phase of the modulating elements. It carries no matter or signal and can take any value. Slow modulation opens gaps in frequency, fast modulation opens gaps in momentum, and between them lies a transluminal regime where Bloch theory fails \cite{Cassedy1963,Taravati2017,DeckLeger2019,Galiffi2019,Pendry2021,TaravatiDispersion,Caballero2026}. In that regime the points where the wave and the grating move together act as horizons [Fig.~\ref{fig:regimes}(a),(b)], and photon pairs are emitted \cite{Horsley2023,Pendry2026}. Accelerated modulation curves space-time for light and can emulate black and white holes in a homogenized medium \cite{Bahrami2023}; here the velocity is uniform and the geometry is resolved within each period. To our knowledge, the two limits have not been placed in one geometry, and no measurement has been proposed that connects them.

Here we do both. The correspondence is kinematic: it concerns fields on a prescribed background, not the dynamics of gravity. (i) We show that a medium in which only $\varepsilon$ (or only $\mu$) is modulated realizes a known effective metric exactly, at every $\vm$ and without impedance matching, with a scale factor fixed by the refractive index. (ii) We derive the horizon threshold and the expansion rate in closed form. (iii) We show that pairs are emitted symmetrically in the cosmological regime and forward in the horizon regime, and that a classical seed reveals this change at room temperature.

\textit{One metric for all modulation velocities.}---Consider a lossless, nondispersive, and nonmagnetic medium, or equivalently a transmission line with inductance $L$ and capacitance $C(z,t)$ per unit length. Let $Q(z,t)$ be the charge displaced through position $z$, so that the current is $I=\partial_tQ$ and the line charge density is $-\partial_zQ$. The telegrapher's equations reduce to
\begin{equation}
\partial_t^2Q=\partial_z\!\left[c^2(z,t)\,\partial_zQ\right],\qquad c^2=\frac{1}{LC}=\frac{1}{\mu\varepsilon}.
\label{eq:wave}
\end{equation}
Equation~(\ref{eq:wave}) contains the reflections caused by the changing impedance; no slowly varying approximation has been made. Now take a massless, minimally coupled field $\chi$ in 3+1 dimensions, $\partial_\mu(\sqrt{-g}\,g^{\mu\nu}\partial_\nu\chi)=0$, with
\begin{equation}
ds^2=a^6\,\cb^2dt^2-a^2\left(dx^2+dy^2+dz^2\right),\qquad a^4=\frac{c^2(z,t)}{\cb^2},
\label{eq:metric}
\end{equation}
where $\cb$ is a reference speed. Since $\sqrt{-g}\,g^{tt}$ is constant and $\sqrt{-g}\,g^{zz}\propto-a^4$, a field that depends only on $z$ and $t$ satisfies Eq.~(\ref{eq:wave}) identically (End Matter). The refractive index $n=\cb/c$ therefore fixes a local scale factor,
\begin{equation}
a(z,t)=n^{-1/2}(z,t)\propto\varepsilon^{-1/4}(z,t).
\label{eq:a}
\end{equation}
Equation~(\ref{eq:metric}) is the acoustic metric \cite{Unruh1981,Barcelo2011} of a fluid at rest whose density varies as $c^2$, a form used before for cosmological analogues \cite{Barcelo2003}. The new point is that modulating the permittivity alone imposes exactly this relation between density and speed. The mapping therefore holds for any profile $\varepsilon(z,t)$, and no matched modulation of $\mu$ is needed. A homogeneous medium with matched $\varepsilon$ and $\mu$ also models an expanding universe, but creates no photons \cite{Landau2025}. The mapping applies to plane waves along $z$. A wave with varying impedance has no metric in 1+1 dimensions \cite{Barcelo2011}; here the backscattering is accounted for by the transverse directions of the 3+1 geometry. The same result holds when only the permeability is modulated, $a\propto\mu^{-1/4}$, with $Q$ replaced by the node flux; a line of flux-tuned Josephson junctions \cite{Nation2009,TaravatiJJ} is an example. In each case the dual variable sees the inverse scale factor, with the same light cones, horizons, and pair creation.

When $c$ depends only on time, Eq.~(\ref{eq:metric}) is the spatially flat Friedmann-Lema\^itre-Robertson-Walker (FLRW) metric written in harmonic time $t$, with cosmic time $dT=a^3dt$. Each polarization of a gravitational wave obeys the same equation in that background \cite{Grishchuk1975}. When $c$ depends on $\xi=z-\vm t$, the metric has the Killing vector $\partial_t|_\xi$, with norm $a^2(c^2-\vm^2)$. It changes sign where $c=\vm$: these surfaces are horizons, and beyond them the roles of time and space along the Killing flow are exchanged.

We use the modulation $c^2=\cb^2[1+m\cos(\kappa z-\Omega t)]$, with $\lambda_0=2\pi\cb/\Omega$ and $k_0=\Omega/\cb$. A single parameter, $\cb/\vm=\kappa/k_0$, then selects the geometry [Fig.~\ref{fig:regimes}(c)--(e)]. For $|\vm^2/\cb^2-1|>m$ there are no horizons: the medium is a crystal with complex wave number at low velocity [Fig.~\ref{fig:disp}(a), End Matter], and with complex frequency at high velocity [Fig.~\ref{fig:disp}(c)]. Figure~\ref{fig:disp}(d) shows both. For $\vm\to\infty$ it is an oscillating universe with $a(t)=(1+m\cos\Omega t)^{1/4}$.

\textit{Horizons and the local Hubble rate.}---In the frame of the modulation a forward ray obeys $\dot\xi=c(\xi)-\vm$. Horizons lie at $\cos\kappa\xi_h=(\vm^2/\cb^2-1)/m$, one black and one white in each period. A pulse launched across the black-hole horizon is torn apart [Fig.~\ref{fig:regimes}(f)]. Around this horizon $\dot\xi\simeq H(\xi-\xi_h)$, which has the form of Hubble's law. Neighboring rays separate exponentially and the wavelength stretches as $e^{Ht}$; around the white-hole horizon it contracts at the same rate. The rate is
\begin{equation}
H=\left|\frac{\partial c}{\partial\xi}\right|_{\xi_h}\!=\frac{m\,\Omega}{2}\,\frac{\cb^2}{\vm^2}\sqrt{1-\frac{1}{m^2}\!\left(\frac{\vm^2}{\cb^2}-1\right)^{\!2}} .
\label{eq:H}
\end{equation}
It equals $m\Omega/2$ at $\vm=\cb$, has the maximum $m\Omega/(2\sqrt{1-m^2})$ at $\vm^2=\cb^2(1-m^2)$, and vanishes as a square root at both edges of the horizon region. We tested Eq.~(\ref{eq:H}) by solving Eq.~(\ref{eq:wave}) in the time domain for short pulses placed on the horizons. The measured rates agree to within 0.5\% [Fig.~\ref{fig:tests}(a), End Matter].

The ray equation $\dot\xi=c(\xi)-\vm$ has the same form as that of outgoing light near a Schwarzschild black hole in the coordinates of freely falling observers, $\dot r=c_0-c_0\sqrt{r_s/r}$, where $c_0$ is the vacuum speed of light and $r_s$ the horizon radius \cite{Unruh1981,Barcelo2011}. The modulation velocity plays the role of the infall velocity, and the horizon lies where it equals the local speed of light [Fig.~\ref{fig:regimes}(a),(b); End Matter, Table~\ref{tab:map}].

$H$ is also the surface gravity of the Killing horizon. Inside it, forward waves have negative frequency in the frame of the modulation [Fig.~\ref{fig:disp}(b)], which allows pair creation. Near a horizon the field is conformally invariant, and a mode of comoving frequency $\omega'$ has negative- and positive-norm parts in the ratio $N_-/N_+=e^{-2\pi\omega'/H}$. The corresponding temperature is
\begin{equation}
k_BT_H=\frac{\hbar H}{2\pi}.
\label{eq:T}
\end{equation}
To test this with all backscattering included, we evolved wave packets backward in time from outside the black-hole horizon with Eq.~(\ref{eq:wave}) and decomposed the result into positive and negative wave numbers. The ratio matches the thermal prediction, evaluated for the finite packet width, to within 0.3\% at six test points [Fig.~\ref{fig:tests}(b)].

Equation~(\ref{eq:T}) holds in the frame of the modulation. In the laboratory, a slab of length $\ell$ blueshifts a wave held at the white-hole horizon by up to $e^{H\ell/\vm}$. This gives an effective laboratory temperature that grows exponentially with length, as found for luminal gratings \cite{Horsley2023}, while $T_H$ itself is independent of $\ell$.

\textit{Homogeneous limit.}---For $\vm\to\infty$ the wave number is conserved and Eq.~(\ref{eq:wave}) becomes $\ddot Q_k+k^2\cb^2a^4(t)Q_k=0$. A change of $a$ mixes $\pm k$ and creates pairs with number $|\beta_k|^2$ \cite{Ganfornina2024}. Figure~\ref{fig:tests}(c) compares a single smooth ramp in the medium with an independent solution of $\chi_{TT}+3(a_T/a)\chi_T+k^2\cb^2\chi/a^2=0$ in cosmic time, for an expansion by a factor 1.24. They coincide to a relative accuracy of $3\times10^{-9}$. For periodic modulation, the same equation is of the Mathieu type and has momentum gaps with growth rate $m\Omega/8$ at $k=k_0/2$ for small $m$. This is the mechanism of parametric resonance considered for the reheating of the early Universe \cite{Kofman1997}. The imaginary quantity is then the frequency, whereas for slow modulation it is the wave number.

\begin{figure}
\centering
\panel{0.49\columnwidth}{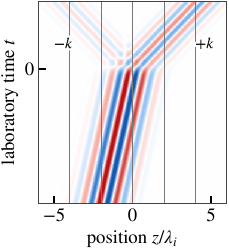}{a}\hfill\panel{0.49\columnwidth}{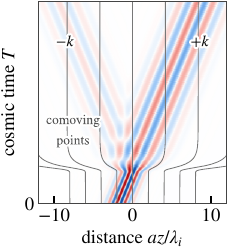}{b}
\caption{An expanding universe in a homogeneous medium. Field of one pulse from a time-domain solution of Maxwell's equations for the ramp $c^2=\cb^2[1+0.9\tanh(t/\tau)]$, which doubles the scale factor. (a) Laboratory coordinates. (b) The same data against distance $az$ and cosmic time $T$, with $a=1$ initially. Gray lines: points fixed in the medium. $\pm k$: original and created wave. Red and blue: positive and negative field. $\lambda_i$: initial wavelength; $\cb\tau=0.22\lambda_i$.}
\label{fig:universe}
\end{figure}

Figure~\ref{fig:universe} shows what this means for a wave. The same simulated pulse is plotted twice. In the laboratory [Fig.~\ref{fig:universe}(a)] the medium does not move; the permittivity falls, the frequency rises, and a wave with $-k$ appears. In the coordinates of Eq.~(\ref{eq:metric}), distance $az$ and cosmic time $T$ [Fig.~\ref{fig:universe}(b)], the points fixed in the medium recede like galaxies, the wavelength is stretched, and light keeps a constant local speed. The $-k$ wave is the classical counterpart of particle creation by the expansion. It has been observed in a switched line as temporal reflection \cite{Moussa2023}.

\begin{figure}
\centering
\panel{0.86\columnwidth}{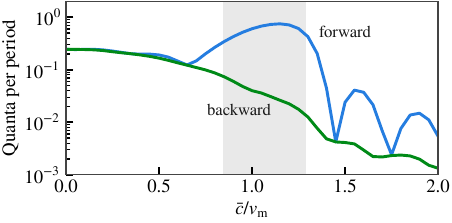}{a}\\[3pt]
\panel{0.86\columnwidth}{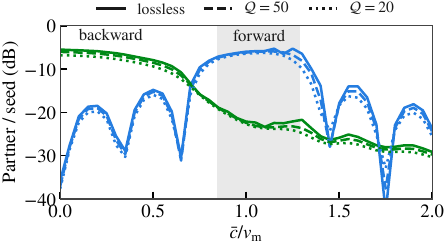}{b}
\caption{Direction of emission, $m=0.4$, $\ell=3\lambda_0$. (a) Quanta emitted per modulation period from vacuum, forward and backward, against $\cb/\vm$. Gray in (a) and (b): horizon region. (b) Classical counterpart in a line with 24 cells per $\lambda_0$. A weak seed at $\omega_s$ enters from the left and the partner at $\Omega-\omega_s$ is recorded at both ends; the quanta ratio is averaged over 15 seeds from $0.15\,\Omega$ to $0.85\,\Omega$. Solid, dashed and dotted lines: no loss, $\mathcal Q=50$ and $\mathcal Q=20$, where $\mathcal Q$ is the varactor quality factor at $\Omega$.}
\label{fig:emission}
\end{figure}

\textit{Emission across the transition.}---Consider a modulated slab of length $\ell=3\lambda_0$ between unmodulated lines. We solve the Floquet scattering problem for all sidebands and both directions, and obtain the Bogoliubov coefficients that connect incoming and outgoing modes (End Matter). Figure~\ref{fig:emission}(a) shows the number of quanta emitted per modulation period from vacuum input, summed over all outgoing frequencies.

In the homogeneous limit the emission is symmetric, with 0.24 quanta per period in each direction. It stays nearly symmetric while $\cb/\vm$ increases to about 0.6. Towards the horizon region the forward emission rises and the backward emission falls. At $\cb/\vm=1.1$ they are 0.73 and 0.031, a ratio of 24. At $\cb/\vm=1.4$, where no horizons exist, the forward emission has dropped to 0.045.

The origin of the directionality is momentum balance \cite{Liberal2024}. Quanta are created in pairs at frequencies $\omega_s$ and $\omega_i=\Omega-\omega_s$, to lowest order, with $k_s+k_i=\kappa$. The homogeneous medium supplies no momentum, so the partners separate as $+k$ and $-k$, as in cosmology. A medium with horizons supplies $\kappa\simeq k_0$, and both partners must travel forward. The same balance underlies co- and counterpropagating down-conversion in nonlinear crystals \cite{Corti2016} and Josephson lines \cite{Praquin2024}. In the present geometry it expresses the symmetry of the spacetime: homogeneous expansion conserves momentum; horizons do not.

\textit{A room-temperature test.}---Vacuum emission at microwave frequencies requires millikelvin temperatures. For example, $\Omega/2\pi=10$~GHz and $m=0.4$ give $T_H\simeq15$~mK at $\vm=\cb$. The Bogoliubov coefficients, however, are properties of the classical wave equation. A seed at $\omega_s$ produces a partner at $\Omega-\omega_s$ whose quanta number relative to the seed is $|\beta|^2$ for that pair of modes. A signal generator and a spectrum analyzer suffice. Stimulated emission from horizons in a gigahertz line was proposed in Ref.~\cite{Horsley2023}; here one line covers both limits.

Figure~\ref{fig:emission}(b) shows this response for a line of 72 varactor cells, including the series resistance of the varactors. With homogeneous modulation the partner leaves backward, at $-5.5$~dB relative to the seed, and only $-36$~dB leaves forward. At $\cb/\vm=1$ it leaves forward, at $-6$~dB, and the backward part is $-22$~dB. The direction reverses, with a contrast above 15~dB. Independent time-domain simulations of the same 72-cell circuit, for a seed at $0.4\,\Omega$ and with and without loss, agree with the scattering calculation to within 0.2~dB for all partner levels above $-30$~dB. Loss has a small effect: with $\mathcal Q=20$ the dominant partner drops by at most 1.3~dB and the contrast changes by less than 1~dB.

\begin{figure}
\centering
\panel{0.49\columnwidth}{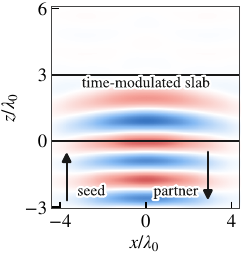}{a}\hfill\panel{0.49\columnwidth}{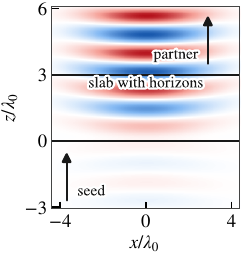}{b}
\caption{Full-wave Maxwell simulation, $m=0.4$, $\ell=3\lambda_0$. Electric field at the partner frequency $0.6\,\Omega$ only, normalized in each panel; the seed beam at $0.4\,\Omega$ enters from below and is not shown. Red and blue: positive and negative field; black lines: slab faces. (a) Homogeneous modulation, $\cb/\vm=0$ (in time only): seed and partner travel in opposite directions, like $\pm k$ in Fig.~\ref{fig:universe}. (b) $\cb/\vm=1$: the moving horizons carry the partner forward.}
\label{fig:em}
\end{figure}

The effect does not depend on the circuit model. Figure~\ref{fig:em} shows a two-dimensional finite-difference time-domain solution of Maxwell's equations for a beam incident on a dielectric slab with permittivity $\varepsilon_b/[1+m\cos(\kappa z-\Omega t)]$. The partner leaves backward at $-8.1$~dB for the homogeneously modulated slab [Fig.~\ref{fig:em}(a)] and forward at $-4.9$~dB for $\cb/\vm=1$ [Fig.~\ref{fig:em}(b)]. The plane-wave calculation gives $-8.0$ and $-5.3$~dB.

The modulation velocity is set only by the phase step between neighboring cells, $\Delta\phi=15^\circ\times\cb/\vm$ for 24 cells per $\lambda_0$. A step of zero gives the oscillating universe, and steps between $12.7^\circ$ and $19.4^\circ$ give horizons. The modulation depth $m=0.4$ requires a capacitance ratio $(1+m)/(1-m)=2.3$. For $\Omega/2\pi=300$~MHz and a 50~$\Omega$ line, each cell has $L=6.9$~nH and a capacitance between 2.0 and 4.6~pF, and $\mathcal Q=50$ corresponds to a series resistance of 3.8~$\Omega$. Homogeneously modulated varactor lines have already shown momentum gaps and gain \cite{ReyesAyona2015,Xiong2025}. Phase control of each cell must be added.

\textit{Discussion.}---The modulation prescribes the metric, which does not satisfy Einstein's equations; nothing here implies that the Universe is driven by an external modulation or that its expansion is periodic. Three limits apply. First, lattice cutoff ends the blueshift at the white-hole horizons, so the laboratory spectrum of a real line is not a clean thermal spectrum. Second, a homogeneously modulated slab oscillates by itself when it is longer than about $2\lambda_0/m$, which sets the length used here. Third, forward emission alone does not prove that a horizon exists: a weakly modulated, phase-matched slab also favors forward pairs, and for small $m$ the width of the forward peak is set by the slab length and not by $m$. The horizon itself is identified by the exponential stretching and compression of pulses at the rate $H$, which exists only for $|\vm^2/\cb^2-1|<m$ and can be measured in the same line.

In conclusion, a traveling-wave-modulated medium realizes a family of spacetimes that connects horizon physics with cosmology through one experimental parameter. The exact scale factor $a=n^{-1/2}$ turns the design of such spacetimes into the choice of a permittivity profile. A dynamical pump, depleted by the quanta it creates, would extend the platform to analogue back-reaction.

\textit{Data availability.}---The code that generates all results is available from the author upon reasonable request.

\clearpage
\onecolumngrid
\begin{center}\textbf{End Matter}\end{center}
\begin{center}
\centering
\panel{0.24\textwidth}{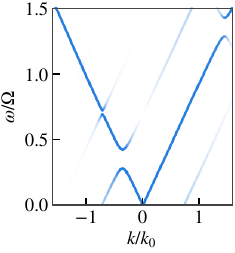}{a}\hfill\panel{0.24\textwidth}{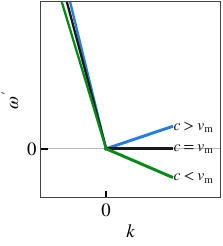}{b}\hfill\panel{0.24\textwidth}{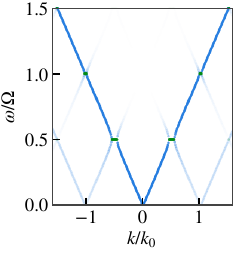}{c}\hfill\panel{0.27\textwidth}{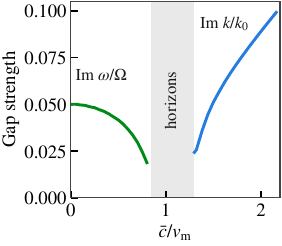}{d}
\figcaption{Dispersion in the three regimes, $m=0.4$. (a) $\cb/\vm=1.8$: frequency gaps, tilted by the modulation. (b) Local dispersion in the frame of the modulation, $\omega'=(\pm c-\vm)k$, in the horizon regime: the forward branch becomes flat at the horizon ($c=\vm$) and has negative frequency inside it, which allows pair creation at zero total $\omega'$. (c) $\cb/\vm=0$: momentum gaps; green marks complex frequency. In (a) and (c) the opacity gives the weight of the fundamental harmonic. (d) Largest imaginary part of the Bloch wave number (blue) and of the Floquet frequency (green) against $\cb/\vm$. In the gray region the truncated Bloch expansion does not converge.}
\label{fig:disp}
\end{center}
\begin{center}
\centering
\panel{0.3376\textwidth}{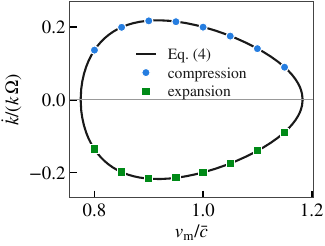}{a}\hfill\panel{0.2993\textwidth}{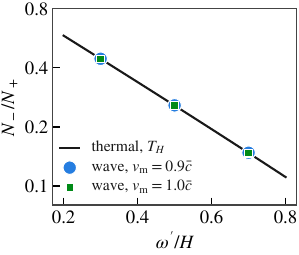}{b}\hfill\panel{0.3231\textwidth}{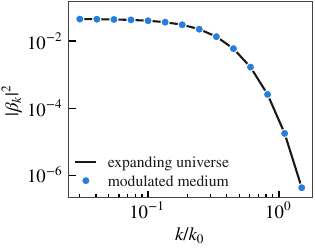}{c}
\figcaption{Tests of the geometry, $m=0.4$. (a) Rate of change of the local wave number at the white-hole (compression) and black-hole (expansion) horizons from time-domain solutions of Eq.~(\ref{eq:wave}) (symbols) and $\pm H$ from Eq.~(\ref{eq:H}) (line). (b) Ratio of negative- to positive-norm content of wave packets traced back to the black-hole horizon (symbols) and the thermal prediction at $T_H$ averaged over the packet spectrum (line). (c) Pair creation by a smooth ramp $c^2=\cb^2[1+m\tanh(\Omega t/2)]$: medium, Eq.~(\ref{eq:wave}) (symbols), and massless field in an FLRW universe solved in cosmic time (line).}
\label{fig:tests}
\end{center}
\newpage
\begin{center}
\begin{minipage}{\textwidth}
\tabcaption{Corresponding quantities of a Schwarzschild black hole of mass $M$ and of the modulated medium in the frame of the modulation. $G$ is the gravitational constant. The correspondence concerns the paths of light and the region near the horizon, which fixes $T_H$. It is not global: the medium has no singularity and no region at infinity, and its $T_H$ refers to frequencies in the frame of the modulation. Backward light that enters the inside region leaves it through the white-hole horizon and reaches the next outside region. No such exit is established for black holes formed by collapse.}
\label{tab:map}
\renewcommand{\arraystretch}{1.08}
\begin{ruledtabular}
\begin{tabular}{lll}
Quantity & Black hole & Modulated medium\\
\hline
Speed of light & $c_0$, uniform & $c(\xi)=\cb\sqrt{1+m\cos\kappa\xi}$, varies in the medium\\
Speed of the flow against it & $c_0\sqrt{r_s/r}$, infall of space & $\vm=\Omega/\kappa$, uniform\\
Net speed of forward (outgoing) light & $\dot r=c_0-c_0\sqrt{r_s/r}$ & $\dot\xi=c(\xi)-\vm$\\
Position of the horizon & $r=r_s=2GM/c_0^2$ & $c(\xi_h)=\vm$, or $\cos\kappa\xi_h=(\vm^2/\cb^2-1)/m$\\
Condition for a horizon & $M>0$ & $|\vm^2/\cb^2-1|<m$\\
Stretching rate at the horizon & $c_0/(2r_s)$ & $H$, Eq.~(\ref{eq:H})\\
At the horizon & distant view: clocks stop & forward light at rest in the moving frame\\
Inside (space and time exchanged) & inward fall unavoidable & falling behind unavoidable\\
Hawking temperature & $\hbar c_0/(4\pi k_Br_s)$ & $\hbar H/(2\pi k_B)$\\
Horizons & one & one black and one white in each period $2\pi/\kappa$\\
Outside region ends at & infinity & the next white-hole horizon ahead\\
Inside region ends at & singularity, $r=0$ & the white-hole horizon behind\\
\end{tabular}
\end{ruledtabular}
\end{minipage}
\end{center}
\twocolumngrid

\textit{Derivation of Eqs.~(\ref{eq:wave})--(\ref{eq:H}).}---For a plane wave along $z$, Maxwell's equations are $\partial_zH_y=-\partial_tD_x$ and $\partial_zE_x=-\partial_tB_y$. The first holds identically for $D_x=-\partial_zQ$ and $H_y=\partial_tQ$. With $E_x=D_x/\varepsilon(z,t)$ and $B_y=\mu H_y$, the second gives Eq.~(\ref{eq:wave}). Now take $ds^2=N^2dt^2-a^2(dx^2+dy^2+dz^2)$ with $N$ and $a$ unknown. Then $\sqrt{-g}=Na^3$, and a massless field $\chi(z,t)$ obeys
\[
\partial_t\!\left(\frac{a^3}{N}\,\partial_t\chi\right)=\partial_z\!\left(Na\,\partial_z\chi\right).
\]
Nothing multiplies the time derivative in Eq.~(\ref{eq:wave}), so $a^3/N$ must be constant. The choice $N=a^3\cb$ gives $\partial_t^2\chi=\partial_z(\cb^2a^4\partial_z\chi)$, which is Eq.~(\ref{eq:wave}) if and only if $a^4=c^2/\cb^2$. In $d$ spatial dimensions the condition is $a^{2d-2}=c^2/\cb^2$, which has no solution for $d=1$ unless $c$ is constant. For Eq.~(\ref{eq:H}), $c(\xi)=\cb\sqrt{1+m\cos\kappa\xi}$ has the slope $|\partial_\xi c|=\cb^2m\kappa|\sin\kappa\xi|/(2c)$, evaluated at $c=\vm$ with $\kappa=\Omega/\vm$.

\textit{Floquet scattering.}---The line is a ladder of cells of length $d$. In terms of $Q$, cell $j$ obeys $\ddot Q_j=(\cb/d)^2[p_{j+1/2}(Q_{j+1}-Q_j)-p_{j-1/2}(Q_j-Q_{j-1})]$ with $p_j(t)=1+m\cos(\kappa jd-\Omega t)$. We expand $Q_j=\sum_nQ_{j,n}e^{-i(\omega+n\Omega)t}$, eliminate the interior cells by doubling the segment length, and match to semi-infinite unmodulated ladders. Sidebands are kept to 1.35 times the ladder cutoff. Amplitudes are normalized to the conserved action flux, so that in the absence of loss the scattering matrix satisfies $S^\dagger\eta S=\eta$ with $\eta=\mathrm{diag}[\mathrm{sgn}(\omega+n\Omega)]$. This is the condition that the output operators satisfy bosonic commutation relations; it holds to $5\times10^{-11}$ in our results. The number of quanta leaving in channel $\mu$ with positive frequency is $\sum_{\nu:\,\omega_\nu<0}|S_{\mu\nu}|^2$ for vacuum input. Integrating over $\omega$ and summing over $n$ gives the number per period. Figure~\ref{fig:emission}(a) uses 48 cells per $\lambda_0$ and 32 values of $\omega$. Doubling the number of cells per $\lambda_0$ from 64 to 128 changes the forward emission by less than 0.2\% and the backward emission in the horizon region by 8\%.

\textit{Loss.}---A varactor with series resistance $R_s$ has the voltage $V=q/C+R_s\dot q$, which adds $-i(\omega+n\Omega)R_s$ to the diagonal of the elastance matrix. We quote $\mathcal Q=1/(\Omega C_0R_s)$, where $C_0$ is the capacitance at $c=\cb$. Loss in the inductors and the power drawn from the modulation source are not included.

\textit{Self-oscillation.}---For $\vm\to\infty$, coupled-mode theory gives a growth rate $m\Omega/8$ for the pair at $\pm k_0/2$ and an oscillation threshold $\ell_c=2\lambda_0/m$, that is $5\lambda_0$ for $m=0.4$. The scattering calculation diverges near $4.9\lambda_0$. The slab with $\ell=3\lambda_0$ is below this threshold.

\textit{Maxwell simulation.}---The Yee scheme for $(E_y,H_x,H_z)$ uses 60 cells per $\lambda_0$, background permittivity $\varepsilon_b=4\varepsilon_0$, $\Omega/2\pi=300$~MHz, and a beam of waist $2.6\lambda_0$. The displacement field is advanced first and the electric field follows from the instantaneous permittivity; schemes for such media are reviewed in Ref.~\cite{TaravatiFDTD}. The outer layers absorb. The field is recorded over ten modulation periods after 24 periods, and the forward and backward waves are separated through their angular spectra. The quanta ratio is the ratio of power flux divided by frequency.

\textit{Thermal test.}---The final packet is $Q\propto c^{-1/2}\exp(i\omega's-s^2H^2/w^2)$, where $s=\int d\xi/(c-\vm)$ is measured from a point $0.02\lambda_0$ outside the horizon and $w=1.2$. It is evolved backward for a time $2.5/H$. The spectrum in $\omega'/H$ is Gaussian with width $1/w$, and the thermal ratio is averaged with this weight and the flux factor $\omega'$. The backscattered fraction at the final step is below $10^{-4}$.
\end{document}